\documentclass[letterpaper]{article} 
\usepackage{aaai2027}  
\usepackage[hyphens]{url}  
\usepackage{graphicx} 
\usepackage{natbib}  
\usepackage{caption} 
\usepackage{algorithm}
\usepackage{algorithmic}
\usepackage{array}
\usepackage{tabularx}
\usepackage[table]{xcolor}
\definecolor{defaultgray}{gray}{0.90}
\usepackage{newfloat}
\usepackage{multirow}
\usepackage{amsmath}
\usepackage{amsfonts}
\usepackage{listings}
\DeclareCaptionStyle{ruled}{labelfont=normalfont,labelsep=colon,strut=off} 
\floatstyle{ruled}
\newfloat{listing}{tb}{lst}{}
\floatname{listing}{Listing}

\usepackage{booktabs}

\title{Retrieval-Augmented Activation Steering for Fine-Grained Molecule Editing}
\author{
    Yan Sun,
    Bochen Dong,
    Lianghong Chen,
    Pingzhao Hu\corresponding
}
\affiliations{
    Western University\\
    London, Ontario, Canada\\
    phu49@uwo.ca
}

\begin{document}

\maketitle

\begin{abstract}
Molecular property optimization aims to improve selected properties of
a lead molecule while preserving its desirable structural
characteristics. Recent advances in molecular optimization and editing have improved the
ability to generate molecules with desired properties, but accurately
controlling the magnitude of property changes while preserving the
input structure remains challenging. We propose \textbf{RASE}
(\textbf{R}etrieval-\textbf{A}ugmented Activation
\textbf{S}teering for Molecular \textbf{E}diting), a framework for
query-specific quantitative control over a frozen molecular editor.
For each editing query, \textbf{RASE} retrieves relevant molecular editing pairs
and uses them to adapt a lightweight variational steering module. A
molecule-dependent representation and an explicit property-change
condition are combined to generate a query-specific steering vector,
which is injected into an intermediate hidden layer of the frozen
backbone. This design enables explicit control over both the direction
and magnitude of property changes without updating the molecular
editor, and further supports compositional multi-property editing. Experiments on the Molecular Editing with Guided Action (MEGA)
benchmark demonstrate that \textbf{RASE} improves
property-change accuracy and editing success over the
frozen molecular editor.
\end{abstract}

\begin{links}
    \link{Code}{https://github.com/syan1992/RASE}
\end{links}

\section{Introduction}
\label{introduction}

Lead optimization is a critical stage of drug discovery that aims to improve molecular properties, including potency, selectivity, and ADMET (absorption, distribution, metabolism, excretion, and toxicity), through iterative chemical modifications while preserving desirable pharmacological and structural characteristics~\cite{ASHENDEN2021103}. In practical medicinal chemistry, this process is not simply a matter of maximizing an individual property. Instead, compounds must be progressively guided toward project-specific and lower-risk regions of molecular property space while balancing biological activity, physicochemical properties, and developability considerations~\cite{leeson2015molecular}. Starting from an existing lead molecule is therefore particularly valuable, as it allows favorable substructures and previously established pharmacological characteristics to be retained during optimization~\cite{zhang2024deep}. Accordingly, a central problem in molecular optimization is how to translate a desired property objective into an effective structural modification of the current lead molecule while maintaining molecular validity and structural similarity.

\begin{figure}[t]
\centering
\includegraphics[
  width=\columnwidth
]{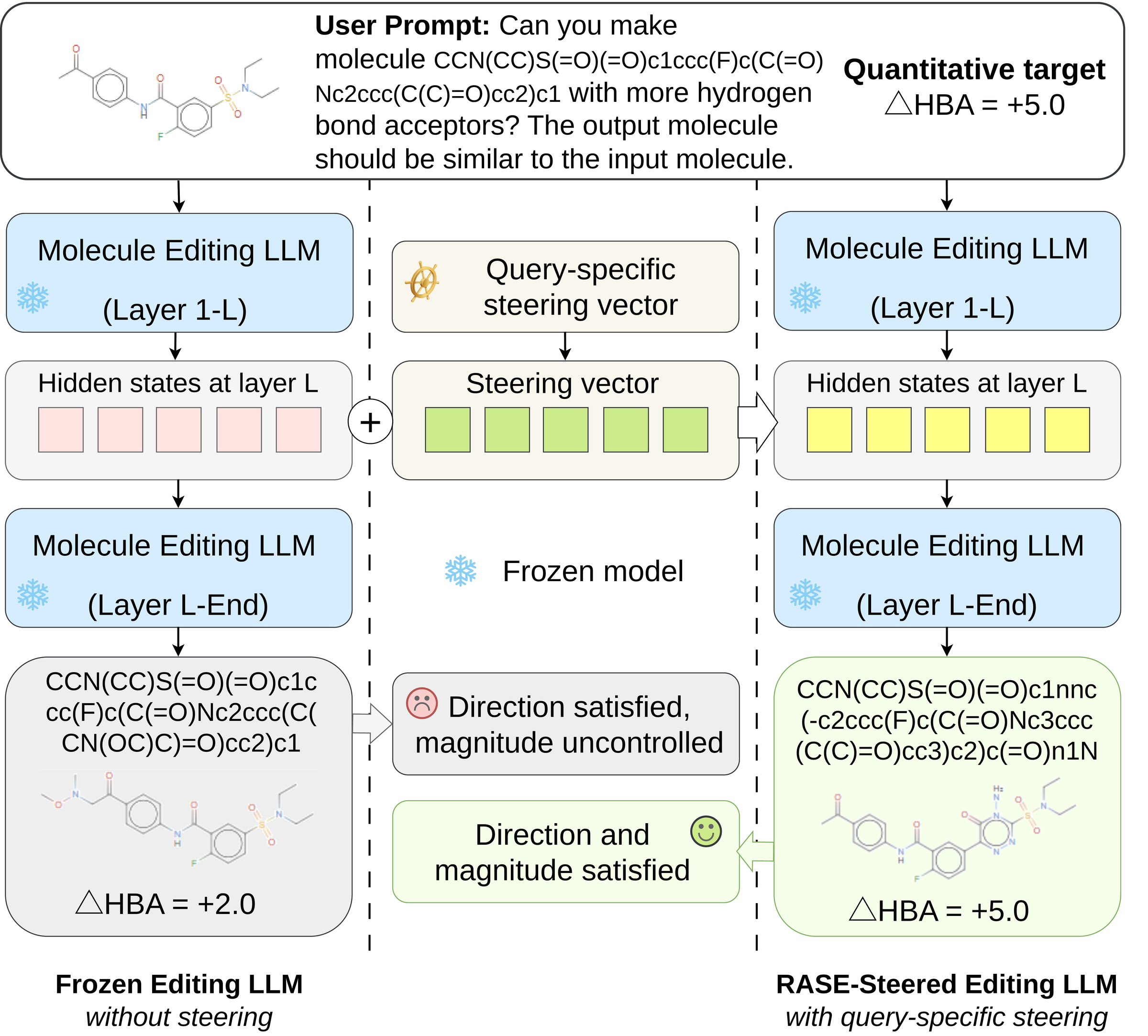}
\caption{
Illustration of fine-grained molecular property editing with
\textbf{RASE}. A frozen molecular editing model typically receives only
a directional property instruction and therefore cannot explicitly
control the magnitude of the resulting property change. \textbf{RASE}
augments the frozen editor with a query-specific steering vector
conditioned on the requested quantitative change, enabling control over
both the direction and magnitude of molecular property editing.
}
\label{fig:RASE_intro}
\end{figure}

Existing molecular optimization methods incorporate property
objectives through different optimization and editing paradigms.
Reinforcement learning-based methods, such as GCPN~\cite{you2018graph},
GraphAF~\cite{shi2020graphaf}, and
REINVENT4~\cite{loeffler2024reinvent}, guide molecular optimization
using predefined reward functions. More recently, LLM-based molecular
editors formulate molecular optimization as instruction-following
over an input molecule. DrugAssist~\cite{ye2025drugassist} supports
directional, threshold-based, and range-constrained instructions
and iteratively refines its outputs using retrieved examples and
property feedback, whereas MEGA (Molecular Editing with Guided
Action)~\cite{mega2025} demonstrates that a pretrained molecular
language model can directly modify an input molecule according to
a property instruction.

Despite these advances, fine-grained molecular property editing
remains challenging. Reinforcement learning-based methods can
optimize quantitative objectives but typically require repeated
molecular sampling, reward evaluation, and task-specific policy
optimization. Instruction-based molecular editors directly modify
an input molecule according to property instructions but lack an
explicit continuous mechanism for controlling the magnitude of
property changes. Consequently, accurately matching a requested
property change while maintaining molecular validity and structural
similarity remains challenging.

This perspective motivates the use of activation steering as a
complementary control mechanism for molecular editing. Activation
steering modifies the behavior of a pretrained model by intervening in
its intermediate hidden representations while keeping the backbone
parameters frozen
~\cite{zou2023representation,turner2023steering,
rimsky2024steering}. Such interventions provide a lightweight and
adjustable alternative to parameter fine-tuning and can be applied or
removed without modifying the underlying model
~\cite{xu2025easyedit2}. This is particularly suitable
for molecular editing, where models such as MEGA have already learned
general chemical modification patterns, and the remaining problem is to
adapt these capabilities to a specific molecule and quantitative
objective. However, conventional activation steering often relies on global or
task-level directions shared across inputs, although recent studies
have begun to explore semantics-adaptive and input-dependent steering
vectors
~\cite{wang2024semantics,sun2025hypersteer}. Fine-grained
molecular property editing instead requires a query-specific steering
vector, since the appropriate intervention depends jointly on the
molecular structure, the property being optimized, and the requested
direction and magnitude of change.

Motivated by this observation, we propose \textbf{RASE}
(\textbf{R}etrieval-\textbf{A}ugmented Activation
\textbf{S}teering for Molecular \textbf{E}diting). As illustrated in
Figure~\ref{fig:RASE_intro}, \textbf{RASE} augments a frozen molecular
editor with a query-specific steering vector conditioned on the desired
quantitative property change, enabling explicit control over both the
direction and magnitude of molecular editing. Given an input molecule
and a desired property change, \textbf{RASE} retrieves editing pairs
that are similar in both molecular structure and property-change
pattern and uses them to perform lightweight adaptation of a
variational steering module. The input molecule is encoded into a
molecule-dependent latent representation, while the desired property
change is mapped into a shared property condition space and
incorporated through feature-wise modulation during steering-vector
generation. The resulting steering vector is injected into an
intermediate layer of the frozen backbone to modulate molecular
generation toward the specified quantitative objective. By representing
multiple property objectives as linear combinations in the shared
condition space, \textbf{RASE} further supports compositional
multi-property editing using only single-property training examples.

Our main contributions are summarized as follows:

\begin{itemize}

\item We formulate quantitative molecular property editing as a
query-specific activation steering problem over a frozen molecular
editor.

\item We propose \textbf{RASE}, which retrieves relevant molecular
editing pairs and adapts a lightweight variational module to generate
property-conditioned, query-specific steering vectors for single- and
multi-property editing.

\item Experiments on the MEGA benchmark show that
\textbf{RASE} improves property-change accuracy and editing
success over the frozen molecular editor.

\end{itemize}

\section{Related Work}
\label{sec:related_work}

\paragraph{Molecular Editing.}
Molecular editing aims to optimize selected molecular properties by
modifying an existing molecule while preserving its structural
identity. Earlier work formulated molecular optimization as
molecule-to-molecule translation or learned localized transformations
from matched molecular pairs
~\cite{jin2018learning,he2021molecular}. Recent approaches increasingly
formulate molecular editing as instruction- or condition-guided
generation. DrugAssist performs optimization via
natural-language instructions and supports directional,
threshold-based, and range-constrained objectives
~\cite{ye2025drugassist}. MEGA provides large-scale parent--child editing
pairs annotated with property objectives and fragment edit
actions, enabling pretrained models to learn general molecular
editing behaviors~\cite{mega2025}. Meanwhile, REINVENT4 performs
iterative molecular optimization through reinforcement learning with
task-specific scoring functions~\cite{loeffler2024reinvent}.
These methods optimize molecular properties through model training,
instruction conditioning, or reinforcement learning. In contrast,
RASE adapts a frozen molecular editor at inference time using
retrieved editing pairs and activation steering.

\paragraph{Activation Steering.}
Activation steering controls pretrained models by intervening in their
intermediate representations during the forward pass without updating
the backbone parameters. Prior work has shown that model behavior can be
manipulated through directions in hidden-representation space
~\cite{zou2023representation,turner2023steering,rimsky2024steering}.
More recent studies further explore input-dependent and dynamically
generated steering interventions
~\cite{wang2024semantics,sun2025hypersteer,xu2025easyedit2}.
In molecular generation, SpaRE~\cite{li2026controllable} leverages sparse,
chemically interpretable features to control local molecular structures
and global physicochemical properties.
Unlike SpaRE's concept-based manipulation, RASE learns steering
distributions from retrieved molecular editing pairs through
query-specific adaptation, explicitly conditioning on the source
molecule and desired numerical property changes while keeping
the molecular editor frozen.

\begin{figure*}[htbp]
\centering
\includegraphics[
    width=\textwidth,
]{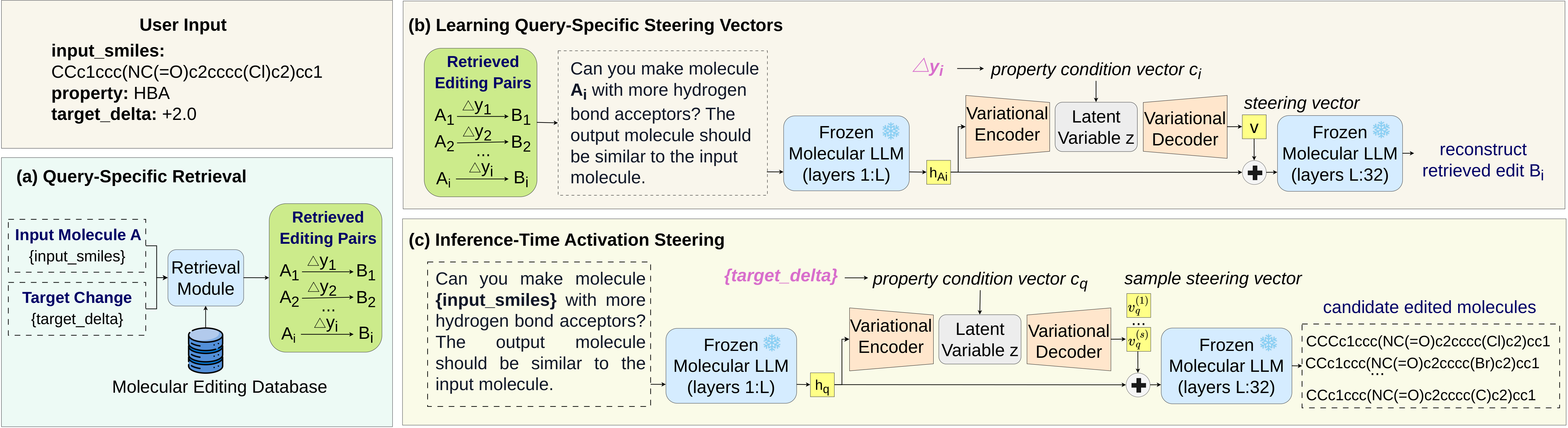}
\caption{
Overview of \textbf{RASE}. 
(a) For each editing query, structurally similar editing pairs with
relevant property changes are retrieved from the molecular editing
database.
(b) The retrieved pairs provide local supervision for adapting a
lightweight variational steering module while the molecular editing
backbone remains frozen.
(c) At inference time, the adapted module generates query-specific
steering vectors conditioned on the input molecule and requested
property change, which are injected into an intermediate hidden layer
to produce candidate edited molecules.
}
\label{fig:rase_framework}
\end{figure*}

\section{Method}
\label{sec:method}

\subsection{Problem Formulation}

Let $x$ denote an input molecule and
$\Delta\mathbf{y}\in\mathbb{R}^{m}$ denote the desired changes in
$m$ molecular properties. Given a molecular property evaluator
$f(\cdot)\in\mathbb{R}^{m}$, the goal is to generate an edited molecule
$x'$ whose property change matches the requested objective while
preserving structural similarity:

\begin{equation}
\begin{aligned}
\min_{x'} \quad &
\left\|
f(x') - f(x) - \Delta\mathbf{y}
\right\|_{1} \\
\text{s.t.} \quad &
\operatorname{Sim}(x,x') \geq \tau .
\end{aligned}
\label{eq:problem_formulation}
\end{equation}

Here, $\operatorname{Sim}(\cdot,\cdot)$ measures molecular
similarity, and $\tau$ is the minimum similarity threshold. For each
editing query $q=(x,\Delta\mathbf{y})$, \textbf{RASE} learns a
query-specific intervention in the intermediate representations of the
molecular editing backbone $M_{\Theta}$, while keeping backbone
parameters $\Theta$ frozen.

Figure~\ref{fig:rase_framework} presents the overall framework.
RASE first retrieves molecular editing pairs relevant to the input
molecule and requested property change. These pairs are used to adapt a
lightweight variational steering module for the current query. At
inference time, the adapted module produces query-specific steering
vectors that are injected into an intermediate layer of the frozen
molecular editor to guide candidate generation toward the requested
quantitative objective.

\subsection{Query-Specific Retrieval for Local Adaptation}

\textbf{RASE} retrieves molecular editing examples that are relevant to both the
query molecule and the requested property change. We define the editing
database as

\begin{equation}
\mathcal{D}
=
\left\{
r_i
\right\}_{i=1}^{N},
\qquad
r_i
=
\left(
x_i^{\mathrm{s}},
x_i^{\mathrm{t}},
\Delta\mathbf{y}_i
\right),
\end{equation}

where $x_i^{\mathrm{s}}$ and $x_i^{\mathrm{t}}$ are the source and
target molecules of the $i$-th editing pair, and

\begin{equation}
\Delta\mathbf{y}_i
=
f\left(
x_i^{\mathrm{t}}
\right)
-
f\left(
x_i^{\mathrm{s}}
\right)
\end{equation}

is the observed property change.

For a query $q=(x,\Delta\mathbf{y})$, RASE excludes editing
pairs with identical source SMILES to the query and selects
the $K$ most relevant pairs based on source-molecule
similarity and property-change proximity:

\begin{equation}
\mathcal{R}_{q}
=
\operatorname{Retrieve}_{K}
\left(
q;
\mathcal{D}
\right).
\end{equation}

The retrieved set $\mathcal{R}_{q}$ provides local supervision for
adapting the query-specific steering module. The detailed retrieval and ranking procedure is
provided in Appendix~\ref{app:retrieval}.

\subsection{Learning Query-Specific Steering Vectors}

Given the retrieved set $\mathcal{R}_{q}$, \textbf{RASE} adapts a
lightweight variational steering module while keeping the molecular
editing backbone frozen. For each retrieved pair, the module predicts a
property-conditioned hidden-state residual from the source-molecule
representation, using the corresponding target molecule as generation
supervision.

\paragraph{Property Condition Encoding.}

We represent the requested property change using a shared condition
mapping constructed from the molecular editing training set. Given a
signed property-change vector
$\Delta\mathbf{y}\in\mathbb{R}^{m}$, the corresponding condition is

\begin{equation}
\mathbf{c}
=
W\Delta\mathbf{y},
\label{eq:property_condition}
\end{equation}

where $W$ is a fixed property-condition matrix shared across all
queries. During adaptation, $\mathbf{c}_i$ is computed from the
observed property change $\Delta\mathbf{y}_i$ of each retrieved pair,
whereas at inference, $\mathbf{c}_q$ is computed from the requested
change $\Delta\mathbf{y}_q$. Details of the construction of $W$ are
provided in Appendix~\ref{app:property_basis}.

\paragraph{Conditional Variational Steering.}
Inspired by variational autoencoders (VAEs) and their
conditional extensions~\cite{kingma2013auto, sohn2015learning},
we parameterize the steering module as a variational
latent model with explicit property conditioning.
This formulation enables sampling multiple query-specific
steering vectors at inference.

For each retrieved source molecule $x_i^s$, we extract the hidden
representations at Transformer layer $l$ and obtain a molecule-level
representation by mean pooling over all token positions:

\begin{equation}
\mathbf{h}_i
=
\operatorname{Pool}
\left(
M_{\Theta}^{1:l}
\left(
x_i^{\mathrm{s}}
\right)
\right).
\end{equation}

A variational encoder maps $\mathbf{h}_i$ to a latent distribution,

\begin{equation}
q_{\phi}
\left(
\mathbf{z}_i
\mid
\mathbf{h}_i
\right)
=
\mathcal{N}
\left(
\boldsymbol{\mu}_i,
\operatorname{diag}
\left(
\boldsymbol{\sigma}_i^2
\right)
\right),
\end{equation}

from which $\mathbf{z}_i$ is sampled using the reparameterization
trick. The encoder receives only the molecular representation
$\mathbf{h}_i$, while the property objective is introduced through
feature-wise linear modulation (FiLM)~\cite{perez2018film}:

\begin{equation}
\widetilde{\mathbf{z}}_i
=
\mathbf{z}_i
\odot
\left[
\mathbf{1}
+
\tanh
\left(
G_{\gamma}
\left(
\mathbf{c}_i
\right)
\right)
\right]
+
G_{\beta}
\left(
\mathbf{c}_i
\right),
\label{eq:film}
\end{equation}

where $G_{\gamma}$ and $G_{\beta}$ are learned projections. The
modulated representation is decoded into a steering vector:

\begin{equation}
\mathbf{v}_i
=
D_{\psi}
\left(
\widetilde{\mathbf{z}}_i
\right)
\in
\mathbb{R}^{d_h}.
\end{equation}

\paragraph{Query-Specific Adaptation Objective.}

For each retrieved pair
$r_i=(x_i^{\mathrm{s}},x_i^{\mathrm{t}},\Delta\mathbf{y}_i)$, the
steering vector is broadcast across all token positions at layer $l$:

\begin{equation}
\widetilde{\mathbf{H}}_{i}^{(l)}
=
\mathbf{H}_{i}^{(l)}
+
\mathbf{1}_{T_i}\mathbf{v}_{i}^{\top},
\label{eq:steering_injection}
\end{equation}

where $\mathbf{1}_{T_i}$ is a length-$T_i$ vector of ones. The modified
representations are then propagated through the remaining frozen layers:

\begin{equation}
\mathbf{O}_i
=
M_{\Theta}^{l+1:L}
\left(
\widetilde{\mathbf{H}}_{i}^{(l)}
\right),
\end{equation}

where $L$ denotes the total number of Transformer layers and
$\mathbf{O}_i$ parameterizes the autoregressive output distribution.

Using the retrieved target molecules as supervision, we optimize the
steering module with an autoregressive generation loss and a
variational regularization term:

\begin{equation}
\begin{aligned}
\mathcal{L}_{\mathrm{adapt}}
=
&\sum_{r_i\in\mathcal{R}_{q}}
\mathcal{L}_{\mathrm{gen}}
\left(
x_i^{\mathrm{t}};
\mathbf{O}_i
\right) \\
&+
\lambda_{\mathrm{KL}}
\sum_{r_i\in\mathcal{R}_{q}}
D_{\mathrm{KL}}
\left[
q_{\phi}
\left(
\mathbf{z}_i
\mid
\mathbf{h}_i
\right)
\Vert
\mathcal{N}
\left(
\mathbf{0},I
\right)
\right].
\end{aligned}
\label{eq:adaptation_loss}
\end{equation}

Here, $\mathcal{L}_{\mathrm{gen}}$ is the autoregressive
cross-entropy loss over the target molecular tokens. All retrieved
pairs jointly adapt the steering-module parameters
$(\phi,\psi,G_{\gamma},G_{\beta})$, while the backbone parameters
$\Theta$ remain frozen.

\subsection{Inference-Time Activation Steering}

After query-specific adaptation, the query molecule $x$ is encoded by
the frozen molecular editor, and its requested property change
$\Delta\mathbf{y}_q$ is mapped to the corresponding condition. The
adapted variational encoder then samples $S$ latent representations:

\begin{equation}
\mathbf{z}_q^{(s)}
\sim
q_{\phi^{*}}
\left(
\mathbf{z}
\mid
\mathbf{h}_q
\right),
\qquad
s=1,\ldots,S,
\label{eq:inference_sampling}
\end{equation}

where $\phi^{*}$ denotes the query-adapted encoder parameters. Each
latent sample is modulated by the property condition and decoded into a
query-specific steering vector $\mathbf{v}_q^{(s)}$.

For multi-property queries, editing pairs for the complete objective are
retrieved when available, and separately for each property otherwise. Each
retrieved pair supervises the steering module with both its property-specific
conditions and the joint condition over the queried properties. At inference,
the property-specific conditions are applied sequentially through FiLM.
Details are provided in Appendix~\ref{app:multi_property_composition}.

Each steering vector is injected at layer $l$ of the frozen molecular
editor to generate one candidate molecule $\hat{x}^{(s)}$. Invalid
candidates are discarded, and the rest are ranked by a
property-matching cost that penalizes deviation from the requested
change and changes in wrong directions:

\begin{equation}
\hat{x}^{*}
=
\arg\min_{
s:\,
\hat{x}^{(s)}
\in
\mathcal{X}_{\mathrm{valid}}
}
d_{\mathrm{match}}
\left(
\hat{x}^{(s)}
\right).
\label{eq:candidate_selection}
\end{equation}

If no candidate meets every objective, a second adaptation round is run on the
residual and the better of the two rounds is returned. The complete definition
of $d_{\mathrm{match}}(\cdot)$ is provided in Appendix~\ref{app:scoring}.

\section{Experiment}
\label{experiment}

\subsection{Experimental Settings}
\paragraph{Datasets.}

We evaluate \textbf{RASE} on the MEGA molecular editing dataset
\cite{mega2025}, which contains 522,058 successful parent--child
editing pairs derived from 4,105 unique parent molecules and 367,954
unique edited molecules. Each pair represents a successful
property-directed molecular edit generated through a single
fragment-level insertion, deletion, or replacement. MEGA is divided
into official 90/10 training and validation splits.

We evaluate all 14 editing tasks, including eight single-property tasks
and six multi-property tasks. For each single-property task, we evaluate
500 parent molecules from the validation split, while 100 parent
molecules are evaluated for each multi-property task. The official
training split is used to construct the retrieval database and the
shared property basis, and no validation pairs are included in the
retrieval database. Detailed task definitions and per-task dataset
statistics are provided in Appendix~\ref{app:mega_details}.

\paragraph{Implementation Details.}
RASE uses the frozen MEGA-GRPO (Llama-3 8B) backbone
with steering vectors injected at layer 16.
The steering module has a latent dimension of 256
and an MLP hidden dimension of 512.
By default, we retrieve $K=10$ editing pairs
(per property for independent retrieval) and adapt
the steering module for $E=15$ epochs using AdamW
with a learning rate of $3\times10^{-4}$.
The KL weight is linearly increased to 0.1 over
the first five epochs.
Unless otherwise specified, we use a candidate budget
of $S=5$ and a random seed of 42.
Budget-matched comparisons use the same candidate
selection criterion.
Additional implementation details are provided in
Appendix~\ref{app:implementation_details}.

\paragraph{Baseline Methods.}
We compare \textbf{RASE} with three representative molecular
optimization methods.

\textbf{MEGA-GRPO} is obtained by post-training
MEGA-SFT with Group Relative Policy Optimization
on the MEGA dataset~\cite{mega2025}.
For budget-matched comparisons, MEGA-GRPO uses
sampling-based decoding to generate $S$ candidates
per query.

\textbf{DrugAssist} is an instruction-based molecular editing
model~\cite{ye2025drugassist}. As its instruction format supports
threshold-based rather than exact quantitative editing, we adapt each
MEGA request to the closest supported instruction by requiring the
target property to change \emph{by at least} the specified amount,
following the \emph{strict} setting in the original paper. 

\textbf{REINVENT4} is a reinforcement-learning-based molecular
optimization framework~\cite{loeffler2024reinvent}. We use its
Mol2Mol molecular optimization model~\cite{tibo2024exhaustive} and,
for each input molecule, construct a task-specific scoring function that
encourages the generated molecule to reach the desired quantitative
property target while preserving structural similarity to the input
molecule. 

Implementation details for \textbf{RASE}, baseline configurations,
hyperparameter settings, candidate-generation budgets, and evaluation
protocols are provided in Appendix~\ref{app:implementation_details}.

\subsection{Evaluation Metrics}

We evaluate molecular editing performance in terms of chemical validity, property controllability, structural preservation, and overall editing success.

\textbf{Direction Accuracy. }
For each target property, Direction Accuracy measures
the fraction of valid outputs that change the property
in the requested direction. For multi-objective editing,
we report All Direction Accuracy (All Dir Acc),
defined as the fraction of valid outputs that satisfy
the requested directions of all properties simultaneously.

\textbf{Property Error. }
For each property, we compute the absolute error between the achieved property change and the target property change:
\begin{equation}
e_i = \left| \Delta_i^{\mathrm{pred}} - \Delta_i^{\mathrm{target}} \right|,
\end{equation}
where $\Delta_i^{\mathrm{target}}$ and $\Delta_i^{\mathrm{pred}}$ denote the target and achieved property changes, respectively. 

\textbf{Success Rate.}
A generated molecule is considered successful if it is chemically valid, all target properties satisfy their target directions, each property error is within its property-specific threshold, and the Tanimoto similarity to the input molecule is at least 0.4. Following editing settings in previous molecular optimization benchmarks, we use property-specific thresholds of 0.5 for LogP, 0.1 for QED, 10 for TPSA, and 1 for both HBA and HBD.

\subsection{Main Results}
\subsubsection{Single-Property Editing}
\begin{table}[t]
\centering
\small
\setlength{\tabcolsep}{3pt}
\begin{tabular*}{\columnwidth}{
@{\extracolsep{\fill}}lcccc@{}}
\toprule
& \multicolumn{2}{c}{MAE $\downarrow$}
& \multicolumn{2}{c}{Success (\%) $\uparrow$} \\
\cmidrule(lr){2-3}
\cmidrule(lr){4-5}
Task & MEGA & RASE & MEGA & RASE \\
\midrule
101 LogP$\downarrow$
& 0.6279 & \textbf{0.2614} & 58.0 & \textbf{74.6}$^{*}$ \\
102 LogP$\uparrow$
& 0.5725 & \textbf{0.2463} & 58.0 & \textbf{76.8}$^{*}$ \\
103 QED$\uparrow$
& 0.0688 & \textbf{0.0598} & 73.0 & 73.0 \\
104 QED$\downarrow$
& 0.0874 & \textbf{0.0644} & 66.0 & \textbf{76.8}$^{*}$ \\
105 TPSA$\downarrow$
& 5.8120 & \textbf{3.3450} & 77.2 & \textbf{78.4} \\
106 TPSA$\uparrow$
& 13.394 & \textbf{4.8690} & 54.4 & \textbf{78.0}$^{*}$ \\
107 HBA$\uparrow$
& 0.7434 & \textbf{0.4653} & 77.6 & \textbf{83.6}$^{*}$ \\
108 HBD$\uparrow$
& 0.4980 & \textbf{0.1576} & 89.8 & \textbf{95.8}$^{*}$ \\
\midrule
Average & -- & -- & 69.3 & \textbf{79.6} \\
\bottomrule
\end{tabular*}
\caption{Comparison between RASE and MEGA-GRPO (MEGA)
on eight single-property editing tasks under matched
candidate budgets ($S=5$). Bold values indicate
superior performance. $^{*}$ denotes a significant
improvement in success rate ($p<0.05$, paired exact
McNemar).}
\label{tab:single_property_backbone}
\end{table}

\begin{figure}[htbp]
    \centering
    \includegraphics[
    width=\columnwidth
    ]{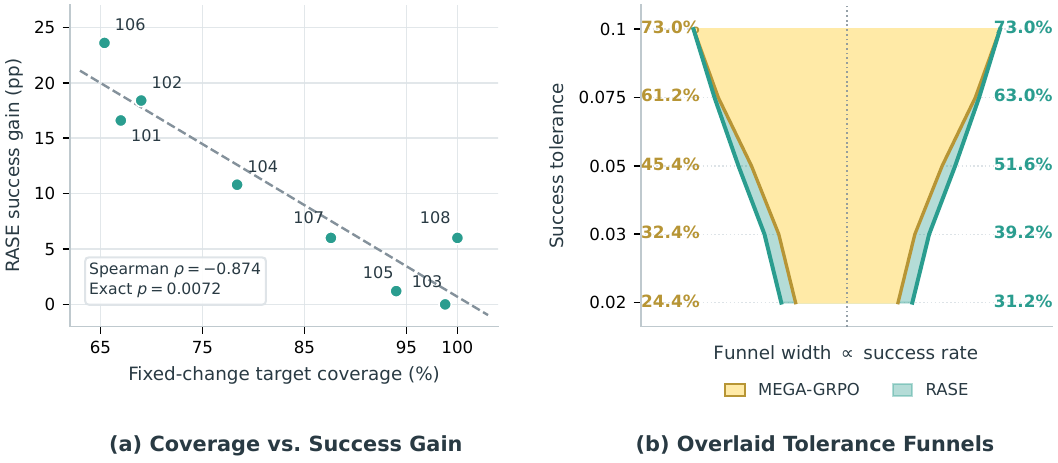}
    \caption{
    Analysis of quantitative editing performance with RASE.
    (a) Success gains versus fixed-change target coverage
    across eight tasks.
    (b) Comparison of success rates under increasingly
strict tolerances on Task~103 (QED$\uparrow$).
    }
    \label{fig:coverage_tolerance}
\end{figure}

\paragraph{Comparison with MEGA-GRPO.}
To assess the contribution of query-specific retrieval
and activation steering, we compare RASE with MEGA-GRPO
under matched candidate budgets and selection criteria.
As shown in Table~\ref{tab:single_property_backbone},
RASE improves the average success rate from 69.25\%
to 79.63\%, achieving higher success rates on seven
of eight tasks and lower MAE on all eight tasks.
Complete results across all four metrics are provided in
Appendix~\ref{app:single_property_results}.

To understand these performance differences, we analyze
fixed-change target coverage, defined as the maximum fraction
of target changes that can be satisfied by a single fixed
property change. As shown in Fig.~\ref{fig:coverage_tolerance}(a),
the success gains achieved by RASE are negatively correlated
with target coverage across the eight tasks
(Spearman $\rho=-0.874$, exact $p=0.0072$).
This suggests that query-specific steering provides greater
benefits when a single fixed change cannot adequately cover
the requested targets.

For Task 103 (QED$\uparrow$), with 98.8\% target coverage,
both methods achieve 73.0\% success at the default tolerance
of 0.1. However, RASE maintains higher success rates under
stricter tolerances (Fig.~\ref{fig:coverage_tolerance}(b)),
achieving 31.2\% versus 24.4\% at a tolerance of 0.02.
This demonstrates finer control over property-change
magnitudes beyond what is reflected by the default
success criterion.

\begin{figure}[t]
\centering
\includegraphics[
    width=\columnwidth
]{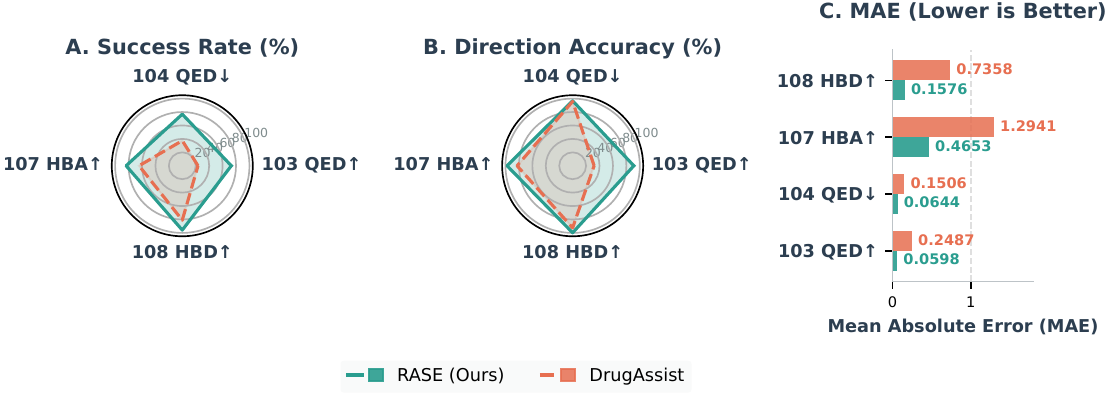}
\caption{
Comparison of RASE and DrugAssist on four shared
single-property tasks in terms of success rate,
direction accuracy, and property-change MAE.
}
\label{fig:drugassist_comparison}
\end{figure}

\paragraph{Comparison with DrugAssist.}
As shown in Fig.~\ref{fig:drugassist_comparison},
RASE achieves better directional and quantitative
control across the four shared single-property tasks,
improving the average success rate from 51.6\% to 82.3\%.
The largest gap appears on QED increase, where success
rises from 23.4\% to 73.0\%.
These results highlight the effectiveness of RASE
under the fine-grained quantitative editing protocol.

\begin{figure}[t]
\centering
\includegraphics[
    width=\columnwidth,
]{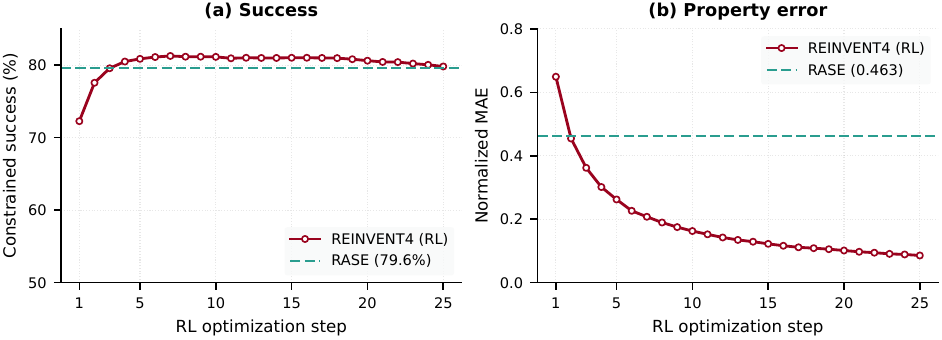}
\caption{
Comparison of RASE with the REINVENT4 optimization
trajectory over 25 reinforcement-learning steps,
averaged across the eight single-property tasks.
}
\label{fig:reinvent_optimization_curve}
\end{figure}

\paragraph{Comparison with REINVENT4.}
REINVENT4 generates up to 800 candidates per query over
25 policy updates with a batch size of 32.
As shown in Fig.~\ref{fig:reinvent_optimization_curve},
RASE achieves higher constrained success and lower
property-change MAE than REINVENT4 at its initial
optimization step.
Continued reinforcement learning substantially reduces
property-change MAE, while the final constrained success
rate remains comparable to that of RASE.
These results highlight the candidate efficiency of
retrieval-guided adaptation without iterative policy
updates.
Per-task trajectories are provided in
Appendix~\ref{app:reinvent_task_curves}.

Representative editing examples across the eight
single-property tasks are provided in
Appendix~\ref{app:editing_cases}.

\subsubsection{Multi-Property Editing}
\mbox{}\par

\begin{figure}[t]
\centering
\includegraphics[width=\columnwidth]{
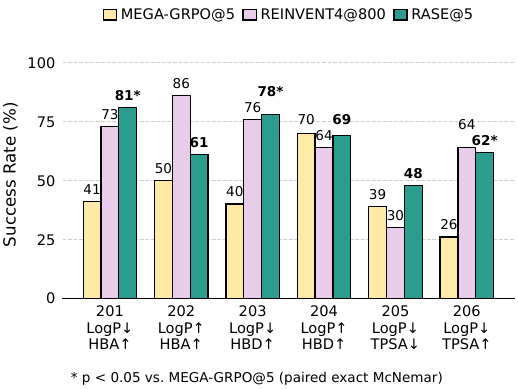}
\caption{Comparison of success rates across the six
dual-property editing tasks.}
\label{fig:dual_property_success}
\end{figure}

\paragraph{In-Distribution Dual-Property Combinations.} We evaluate RASE on the six dual-property tasks in MEGA
(Tasks~201--206) using joint retrieval.
As shown in Fig.~\ref{fig:dual_property_success},
RASE outperforms MEGA-GRPO on five of six tasks under
matched candidate budgets, increasing the average
success rate from 44.3\% to 66.5\%.
The gains on Tasks~201, 203, and 206 are statistically
significant (paired exact McNemar test, $p<0.0001$).
RASE also achieves competitive performance compared
with REINVENT4, which obtains an average success rate
of 65.5\% under a substantially larger candidate budget.
RASE outperforms REINVENT4 on four of the six tasks.
Detailed results are provided in
Appendix~\ref{app:multi_property_results}.

\paragraph{Compositional Editing of Unseen Property Combinations.}
\label{app:unseen_property_combinations}

\begin{table}[t]
\centering
\small
\setlength{\tabcolsep}{3pt}
\begin{tabular*}{\columnwidth}{
@{\extracolsep{\fill}}lccc@{}}
\toprule
Objective & MEGA & REINVENT4 & RASE \\
\midrule
\shortstack[l]{
LogP$\downarrow$+HBA$\uparrow$\\
+HBD$\uparrow$
}
& 42.0 & \textbf{64.0} & 60.0 \\
\shortstack[l]{
LogP$\downarrow$+QED$\uparrow$\\
+HBA$\uparrow$+HBD$\uparrow$
}
& 1.0 & \textbf{14.0} & 9.0 \\
\bottomrule
\end{tabular*}
\caption{
Comparison of success rates (\%) on unseen
three- and four-property combinations.
}
\label{tab:three_four_property}
\end{table}

We evaluate compositional generalization to unseen
three- and four-property combinations using retrieved
single-property editing examples.
As shown in Table~\ref{tab:three_four_property},
RASE improves the success rate from 42.0\% to 60.0\%
on the three-property objective, approaching
REINVENT4 (64.0\%).
On the four-property objective, RASE improves the
success rate from 1.0\% to 9.0\%, but remains below
REINVENT4 (14.0\%).
These results highlight the potential of compositional
steering for unseen property combinations, while
revealing the challenges of satisfying increasingly
complex editing objectives.

\subsection{Ablation and Further Analysis}

\paragraph{Effect of Latent Sampling.}

\begin{figure}[t]
\centering
\includegraphics[width=\columnwidth]{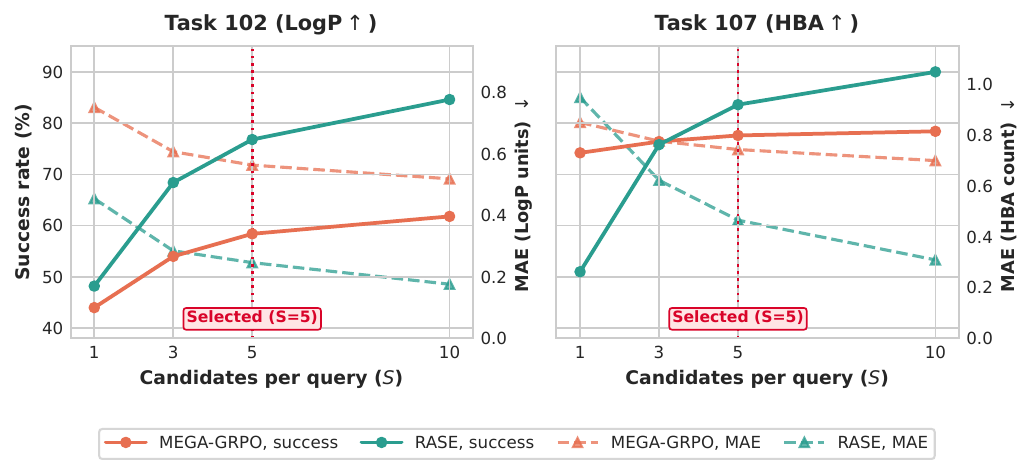}
\caption{Effect of the number of sampled steering vectors
on Task~102 (LogP$\uparrow$) and Task~107 (HBA$\uparrow$).}
\label{fig:ablation_nsamples}
\end{figure}

We investigate the contribution of latent sampling by varying
the candidate budget $S$ on Tasks~102 and 107, each with 500
evaluation molecules. Both RASE and MEGA-GRPO use identical
candidate budgets and selection criteria. As shown in
Fig.~\ref{fig:ablation_nsamples}, at $S=1$, RASE achieves
comparable success on Task~102 (48.2\% versus 44.0\%) but underperforms on Task~107 (51.0\% versus
74.2\%). Increasing $S$ from 1 to 10 improves the success
rate of RASE by 36.4 and 39.0 percentage points on the two
tasks, respectively, compared with 17.8 and 4.2 points for
MEGA-GRPO. On Task~107, MAE decreases from 0.95 to 0.31
for RASE, compared with 0.85 to 0.70 for MEGA-GRPO.

These results suggest that sampling from the learned
steering distribution enables exploration of diverse
query-specific interventions, producing candidate edits
with different property-change magnitudes. Increasing
the sampling budget therefore improves the likelihood
of satisfying the requested quantitative objectives.

\begin{table}[t]
\centering
\small
\setlength{\tabcolsep}{3pt}
\begin{tabular*}{\columnwidth}{
@{\extracolsep{\fill}}lccc@{}}
\toprule
Setting & Dir. $\uparrow$ & MAE $\downarrow$
& Succ. $\uparrow$ \\
\midrule
\multicolumn{4}{l}{
\textit{(a) Structural Similarity (Task 102)}} \\
w/o Sim. & \textbf{95.9} & 0.3690 & 69.0 \\
w Sim.   & 94.8 & \textbf{0.2971} & \textbf{75.0} \\
\midrule
\multicolumn{4}{l}{
\textit{(b) Property Conditioning (Task 101)}} \\
w/o Cond. & 95.8 & 0.268 & 72.0 \\
w Cond.   & \textbf{95.9} & \textbf{0.234}
& \textbf{86.0} \\
\bottomrule
\end{tabular*}
\caption{Ablation studies on structural similarity in retrieval
and explicit property conditioning.}
\label{tab:ablations_combined}
\end{table}

\paragraph{Effect of Structural Similarity in Retrieval.}
We evaluate the contribution of structural similarity to
query-specific retrieval on Task~102. The ablated variant
selects editing pairs using only property-change proximity,
while all other settings remain unchanged. As shown in
Table~\ref{tab:ablations_combined}(a), incorporating
structural similarity improves success from 69.0\% to 75.0\%
and reduces MAE from 0.3690 to 0.2971, with little change
in direction accuracy. This suggests that structural
similarity helps retrieve transformations that better match
the requested magnitude and local chemical context.

\paragraph{Effect of Property Conditioning.}
We evaluate the contribution of explicit property conditioning
on Task~101 by comparing the standard model with a
zero-condition variant ($\mathbf{c}=\mathbf{0}$), while
keeping retrieval and adaptation settings fixed.
As shown in Table~\ref{tab:ablations_combined}(b),
removing the property condition reduces success from
86.0\% to 72.0\% and increases MAE from 0.234 to 0.268,
with little effect on direction accuracy. These results
suggest that retrieval provides guidance on the editing
direction, while explicit conditioning improves control
over the property-change magnitude.

\paragraph{Generalization to Unseen Target Magnitudes.}
We evaluate whether RASE can generalize beyond the
property-change magnitudes observed in retrieved examples.
On Task~101 (100 evaluation molecules), we set the target
magnitude to $|\Delta y|=2.0$ while restricting retrieved
pairs to $|\Delta y_i|\leq1.5$. We compare this setting
with an in-distribution reference ($|\Delta y|=0.8$)
under different candidate budgets.

\begin{table}[t]
\centering
\small
\setlength{\tabcolsep}{3pt}
\begin{tabular*}{\columnwidth}{
@{\extracolsep{\fill}}lcccc@{}}
\toprule
Setting & $S$ & Dir. $\uparrow$ & MAE $\downarrow$
& Succ. $\uparrow$ \\
\midrule
ID ($|\Delta y|=0.8$)
& 5 & 98.0 & 0.306 & 86.0 \\
\midrule
\multirow{4}{*}{OOD ($|\Delta y|=2.0$)}
& 5  & 93.3  & 0.809 & 32.0 \\
& 10 & 100.0 & 0.521 & 52.0 \\
& 30 & 100.0 & 0.270 & 70.0 \\
& 50 & 100.0 & \textbf{0.157} & \textbf{78.0} \\
\bottomrule
\end{tabular*}
\caption{Generalization to target magnitudes beyond the
range of retrieved examples on Task~101 (LogP$\downarrow$).}
\label{tab:target_ood_ablation}
\end{table}

As shown in Table~\ref{tab:target_ood_ablation}, the
out-of-distribution target substantially reduces success
under the same candidate budget ($S=5$). Increasing
$S$ to 50 recovers success to 78.0\% and reduces MAE
to 0.157, suggesting that the learned steering distribution
can support property-change magnitudes beyond retrieved
examples given sufficient candidate exploration.

\paragraph{Generalization to Out-of-Distribution Molecules.}
We evaluate LogP reduction on 200 molecules from the
GSK3$\beta$/JNK3 kinase inhibitor dataset~\cite{jin2020multi}. Among these molecules,
94.9\% have scaffolds absent from the retrieval corpus, and
88.0\% have nearest-neighbor Tanimoto similarities below 0.4,
compared with 37.6\% for in-distribution molecules.
Under the same candidate budget ($S=5$) and selection
criterion, RASE improves success from 53.0\% to 66.5\%
and reduces MAE from 0.629 to 0.338 compared with MEGA-GRPO.
These results suggest that retrieval-guided activation
steering remains effective under substantial structural
distribution shifts.

\paragraph{Editing of Computationally Expensive Properties.}
To investigate the applicability of RASE beyond conventional
molecular descriptors, we evaluate quantitative editing of
the HOMO--LUMO energy gap computed using GFN2-xTB~\cite{bannwarth2019gfn2}.
On 500 evaluation molecules under a matched candidate
budget ($S=5$), RASE improves success from 23.0\% to
30.0\% over MEGA-GRPO and reduces MAE from 0.857 to
0.674~eV, corresponding to a relative error reduction
of 21.4\%. These results suggest that RASE can generalize to
computationally expensive molecular properties without
prior training on property-specific data.

Additional analyses are provided
in Appendix~\ref{app:additional_analysis}.

\section{Conclusion}
We introduced \textbf{RASE}, a retrieval-augmented activation
steering framework for fine-grained molecular editing.
Query-specific variational steering enables quantitative
control over property-change magnitudes without updating
the pretrained molecular editor.
Experiments demonstrate improved editing accuracy and success,
along with competitive performance relative to iterative
reinforcement learning with substantially fewer candidates.
RASE also shows potential for generalizing to unseen
property objectives. The effectiveness of RASE depends on retrieval relevance,
while query-specific adaptation introduces computational
overhead. Structural similarity does not guarantee scaffold
preservation. Future work will improve adaptation efficiency
and incorporate chemical constraints for structural
preservation and multi-property control.

\section*{Acknowledgments}
This work was supported in part by the Canada Research Chairs Tier II Program (CRC-2021-00482), the Canadian Institutes of Health Research (PJT 190272, PJT 204042, CFA-205059), the Natural Sciences and Engineering Research Council of Canada (RGPIN-2026-07632, ALLRP 602759-24), the New Frontiers in Research Fund–Exploration (NFRFE-2025-01310), and the Canada Foundation for Innovation John R. Evans Leaders Fund program (\#43481).

\bibliography{aaai2027}

\clearpage 
\onecolumn 

\appendix
\label{sec:appendix}
\setcounter{secnumdepth}{2}
\setcounter{section}{0}

\renewcommand{\thesection}{\Alph{section}}
\renewcommand{\thesubsection}{\thesection.\arabic{subsection}}
\appendix

\setcounter{secnumdepth}{3}

\section*{Appendix}
\addcontentsline{toc}{section}{Appendix}

\setcounter{section}{1}
\setcounter{subsection}{0}
\setcounter{subsubsection}{0}

\setcounter{secnumdepth}{2}

\renewcommand{\thesection}{\Alph{section}}
\renewcommand{\thesubsection}
  {\thesection.\arabic{subsection}}
\renewcommand{\thesubsubsection}
  {\thesubsection.\arabic{subsubsection}}

\setcounter{figure}{0}
\setcounter{table}{0}
\setcounter{equation}{0}

\renewcommand{\thefigure}
  {\thesection.\arabic{figure}}
\renewcommand{\thetable}
  {\thesection.\arabic{table}}
\renewcommand{\theequation}
  {\thesection.\arabic{equation}}

\makeatletter
\renewcommand{\subsubsection}{%
  \@startsection{subsubsection}{3}{\z@}%
  {-6pt plus -2pt minus -1pt}%
  {-1em}%
  {\normalsize\bfseries}%
}
\makeatother

\subsection{Retrieval Implementation Details}
\label{app:retrieval}

For an editing query
$q=(x,\{\Delta y_k\}_{k\in\mathcal{K}})$, RASE retrieves training
editing pairs that are similar to the query in both property change and
molecular structure.

\subsubsection{Retrieval Database}

For a single-property query, retrieval is performed within the
corresponding single-property task database. For a multi-property query
whose objective combination appears in the training set, retrieval is
performed within the corresponding multi-property task database. For an unseen multi-property combination, retrieval is performed
independently from the corresponding single-property task databases.
The retrieved pairs are then combined to form the local adaptation set
under the composed multi-property condition. We denote the database used for query $q$ by $\mathcal{D}_q$.
For independent multi-property retrieval, the procedure below is
applied separately to each single-property database.

\subsubsection{Retrieval Scoring}

Each editing pair is represented as

\begin{equation}
r_i
=
\left(
x_i^{\mathrm{s}},
x_i^{\mathrm{t}},
\{\Delta y_{i,k}\}_{k\in\mathcal{K}}
\right),
\end{equation}

where $x_i^{\mathrm{s}}$ and $x_i^{\mathrm{t}}$ are the source and
target molecules and $\Delta y_{i,k}$ is the observed change in
property $k$.

We first prefilter candidates according to their property-change
distance:

\begin{equation}
d_{\Delta}(q,r_i)
=
\sum_{k\in\mathcal{K}}
\left|
\Delta y_k-\Delta y_{i,k}
\right|.
\label{eq:delta_dist}
\end{equation}

The $K_{\mathrm{pre}}$ pairs with the smallest distances form the
candidate set

\begin{equation}
\mathcal{P}_{q}
=
\underset{r_i\in\mathcal{D}_{q}}
{\operatorname{TopK}_{K_{\mathrm{pre}}}}
\left[
-d_{\Delta}(q,r_i)
\right].
\label{eq:retrieval_prefilter}
\end{equation}

Within $\mathcal{P}_{q}$, the property-change distance is normalized
separately for each target property:

\begin{equation}
\widetilde{d}_{\Delta}(q,r_i)
=
\sum_{k\in\mathcal{K}}
\frac{
\left|
\Delta y_k-\Delta y_{i,k}
\right|
}{
\max_{r_j\in\mathcal{P}_{q}}
\left|
\Delta y_k-\Delta y_{j,k}
\right|
+\epsilon
}.
\label{eq:normalized_delta_distance}
\end{equation}

This normalization prevents properties with larger numerical scales
from dominating the retrieval score.

Structural similarity is measured using the Tanimoto similarity
between Morgan fingerprints of the query molecule and the retrieved
source molecule:

\begin{equation}
s_{\mathrm{str}}(q,r_i)
=
\operatorname{Tanimoto}
\left(
\operatorname{FP}(x),
\operatorname{FP}(x_i^{\mathrm{s}})
\right).
\label{eq:retrieval_structure_similarity}
\end{equation}

The final retrieval distance is

\begin{equation}
d_{\mathrm{ret}}(q,r_i)
=
\widetilde{d}_{\Delta}(q,r_i)
+
\lambda_{\mathrm{str}}
\left(
1-s_{\mathrm{str}}(q,r_i)
\right).
\label{eq:retrieval_distance}
\end{equation}

The $K$ pairs with the smallest retrieval distances are selected for
query-specific adaptation:

\begin{equation}
\mathcal{R}_{q}
=
\underset{r_i\in\mathcal{P}_{q}}
{\operatorname{TopK}_{K}}
\left[
-d_{\mathrm{ret}}(q,r_i)
\right].
\label{eq:final_retrieval}
\end{equation}

\subsection{Property Basis Construction Details}
\label{app:property_basis}

\subsubsection{Data and Molecular Features}

The shared property basis is constructed using all unique source and
target molecules from the official MEGA training split. Each molecule is represented by an 82-dimensional RDKit descriptor
vector consisting of descriptors from the
\texttt{Chi}, \texttt{Kappa}, \texttt{HallKierAlpha},
\texttt{PEOE\_VSA}, \texttt{SMR\_VSA},
\texttt{SlogP\_VSA}, \texttt{EState}, and
\texttt{BertzCT} families. The five target properties (LogP, QED, TPSA, HBA, and HBD) are
computed using RDKit, yielding the descriptor matrix
$E\in\mathbb{R}^{N_{\mathrm{basis}}\times82}$ and
property matrix
$P\in\mathbb{R}^{N_{\mathrm{basis}}\times5}$.

\subsubsection{PLS-Based Property Basis}

For each property $j$, we fit an independent one-component partial
least squares (PLS) regression model from $E$ to $P_{:,j}$.
The first PLS component defines the descriptor-space direction
$\mathbf{u}_j$, which is normalized as

\begin{equation}
\mathbf{w}_j
=
\frac{\mathbf{u}_j}
{\|\mathbf{u}_j\|_2+\epsilon}.
\end{equation}

Stacking the normalized directions yields the shared property basis

\begin{equation}
W
=
\left[
\mathbf{w}_{\mathrm{LogP}},
\mathbf{w}_{\mathrm{QED}},
\mathbf{w}_{\mathrm{TPSA}},
\mathbf{w}_{\mathrm{HBA}},
\mathbf{w}_{\mathrm{HBD}}
\right]
\in
\mathbb{R}^{82\times5}.
\end{equation}

\subsection{Multi-Property Composition}
\label{app:multi_property_composition}

For multi-property editing, the retrieval strategy depends on
whether editing examples are available for the complete target
property combination.

\paragraph{Joint retrieval.}
When a corresponding multi-property retrieval database is available,
RASE directly retrieves editing pairs based on source-molecule
similarity and property-change proximity across all target
properties.

\paragraph{Independent retrieval.}
For unseen property combinations, RASE retrieves editing pairs
independently from the corresponding single-property task databases.
The retrieved sets are merged, with duplicate source molecules
removed, to form a shared adaptation set.

\paragraph{Query-specific adaptation.}
Regardless of the retrieval strategy, for each retrieved editing
pair $r_i$, we compute the observed property changes
$\Delta y_{i,j_k}$ across all target properties.
Both individual property conditions

\begin{equation}
\mathbf{c}_i^{(k)}
=
\mathbf{w}_{j_k}\Delta y_{i,j_k}
\end{equation}

and a joint condition

\begin{equation}
\mathbf{c}_i^{\mathrm{joint}}
=
\sum_{k=1}^{|\mathcal{K}|}
\mathbf{w}_{j_k}\Delta y_{i,j_k}
\end{equation}

are constructed for each retrieved pair and treated as
separate training samples. All training samples jointly
adapt the same steering module using the objective in
Equation~\eqref{eq:adaptation_loss}.

\paragraph{Multi-property inference.}
During inference, the requested property-specific conditions

\begin{equation}
\mathbf{c}_q^{(k)}
=
\mathbf{w}_{j_k}\Delta y_{q,j_k}
\end{equation}

are applied sequentially through FiLM. Starting from the
sampled latent representation

\begin{equation}
\widetilde{\mathbf{z}}_q^{(s,0)}
=
\mathbf{z}_q^{(s)},
\end{equation}

the latent representation is recursively updated as

\begin{equation}
\begin{aligned}
\widetilde{\mathbf{z}}_q^{(s,k)}
={}&
\widetilde{\mathbf{z}}_q^{(s,k-1)}
\odot
\left[
\mathbf{1}
+
\tanh\left(
G_{\gamma}(\mathbf{c}_q^{(k)})
\right)
\right]\\
&+
G_{\beta}(\mathbf{c}_q^{(k)}).
\end{aligned}
\end{equation}

After all target properties have been applied, the final
latent representation
$\widetilde{\mathbf{z}}_q^{(s,|\mathcal{K}|)}$
is decoded into the steering vector. The generated
candidates are jointly evaluated against all requested
property changes.

\paragraph{Residual refinement.}
If the first round fails to satisfy all property objectives,
the selected molecule is used as the input for a second
editing round. A new steering module is adapted using
retrieved editing pairs associated with the unsatisfied
objectives. The remaining signed property changes are
combined into a joint condition and applied through a
single FiLM modulation. Each round generates $S$ candidates,
with at most two editing rounds per query. The final output
is selected by evaluating the results of both rounds against
the original input molecule and property objectives.

\subsection{Candidate Scoring and Selection}
\label{app:scoring}

For a valid candidate $\hat{x}^{(s)}$, let
$\delta_j^{(s)}=p_j(\hat{x}^{(s)})-p_j(x)$
denote the achieved change in property $j$, where
$p_j(\cdot)$ is the corresponding RDKit property evaluator.

Candidates are ranked using

\begin{equation}
d_{\mathrm{match}}
=
\sum_{j\in\mathcal{K}}
\left|
\delta_j^{(s)}-\Delta y_j
\right|
+
\lambda_{\mathrm{dir}}
\left(
1-\mathbb{1}_{\mathrm{dir}}^{(s)}
\right),
\label{eq:dmatch}
\end{equation}

where $\mathbb{1}_{\mathrm{dir}}^{(s)}$ equals 1 only if all target
properties change in the requested directions.
Throughout all experiments, we use
$\lambda_{\mathrm{dir}}=1000$.
The candidate with the smallest
$d_{\mathrm{match}}$
is selected as the final prediction.
Candidates that cannot be parsed by RDKit or whose target properties
cannot be evaluated are discarded before ranking.

The selected candidate is considered successful if it is chemically
valid, satisfies the requested direction for every target property,
and fulfills

\begin{equation}
\left|
p_j(\hat{x}^{*})-p_j(x)-\Delta y_j
\right|
\le
\tau_j,
\quad
\forall j\in\mathcal{K},
\qquad
\operatorname{Tanimoto}
\!\left(
\operatorname{FP}(x),
\operatorname{FP}(\hat{x}^{*})
\right)
\ge
\tau_{\mathrm{tan}}.
\end{equation}

We use
$\tau_{\mathrm{tan}}=0.4$
and property-specific thresholds of
0.5 (LogP),
0.1 (QED),
10.0 (TPSA),
and 1.0 (HBA/HBD).
Morgan fingerprints are computed with radius 2 and 2048 bits.

\subsection{MEGA Dataset Statistics}
\label{app:mega_details}

\begin{table}[htbp]
\centering
\vspace{2mm}

\small
\renewcommand{\arraystretch}{1.15} 
\begin{tabularx}{\textwidth}{@{} c >{\raggedright\arraybackslash}X r c >{\raggedright\arraybackslash}X r @{}}
\toprule
\multicolumn{3}{c}{\textbf{Single-property tasks}} & \multicolumn{3}{c}{\textbf{Multi-property tasks}} \\
\cmidrule(lr){1-3} \cmidrule(lr){4-6}
\textbf{ID} & \textbf{Objective} & \textbf{\# Pairs} & \textbf{ID} & \textbf{Objective} & \textbf{\# Pairs} \\
\midrule
101 & LogP$\downarrow$  & 43,463 & 201 & LogP$\downarrow$+HBA$\uparrow$  & 41,005 \\
102 & LogP$\uparrow$    & 43,443 & 202 & LogP$\uparrow$+HBA$\uparrow$    & 40,933 \\
103 & QED$\uparrow$     & 17,774 & 203 & LogP$\downarrow$+HBD$\uparrow$  & 41,005 \\
104 & QED$\downarrow$   & 42,793 & 204 & LogP$\uparrow$+HBD$\uparrow$    & 39,978 \\
105 & TPSA$\downarrow$  & 27,401 & 205 & LogP$\downarrow$+TPSA$\downarrow$ & 20,243 \\
106 & TPSA$\uparrow$    & 41,005 & 206 & LogP$\downarrow$+TPSA$\uparrow$  & 41,005 \\
107 & HBA$\uparrow$     & 41,005 & --- & ---                              & ---    \\
108 & HBD$\uparrow$     & 41,005 & --- & ---                              & ---    \\
\midrule
\multicolumn{5}{r}{\textbf{Total}} & \textbf{522,058} \\
\bottomrule
\end{tabularx}
\caption{MEGA task definitions and numbers of successful editing pairs. Arrows indicate the desired direction of property change.}
\label{tab:mega_task_statistics}
\end{table}

MEGA contains 522,058 successful molecular editing pairs
covering 14 optimization tasks. Tasks 101--108 correspond
to single-property editing, whereas Tasks 201--206 involve
simultaneous optimization of two molecular properties. The
evaluated properties are LogP, QED, TPSA, HBA, and HBD.

Each editing pair consists of a parent molecule, an edited
child molecule, a natural-language editing instruction, an
edit-operation label (Insert, Delete, or Replace), and the
corresponding property changes. Throughout this work, only
the official training split is used to construct the retrieval
database and the shared property basis, while parent
molecules from the validation split are used for evaluation.

Table~\ref{tab:mega_task_statistics} summarizes the optimization
objective and the number of successful editing pairs for
each task.

\subsection{Implementation Details}
\label{app:implementation_details}

\subsubsection{RASE Implementation}

\paragraph{Variational steering module architecture.}
The steering module consists of a variational encoder and a
FiLM-conditioned decoder.

\textbf{Encoder.}
The encoder maps the pooled hidden representation
$\mathbf{h}_i\in\mathbb{R}^{d_h}$ through an MLP with two
hidden layers, followed by independent linear heads that
predict the latent mean $\boldsymbol{\mu}$ and log-variance
$\log\boldsymbol{\sigma}^2$. The latent representation is
sampled using the standard reparameterization trick.

\textbf{Decoder.}
The decoder applies the FiLM conditioning defined in
Equation~\eqref{eq:film}. Two independent linear projections,
$G_\gamma$ and $G_\beta$, map the property condition to
the multiplicative and additive modulation parameters,
respectively. The modulated latent representation is
then mapped to the steering vector through an MLP
with two hidden layers.

The detailed architecture is summarized in
Table~\ref{tab:cvae_architecture}.

\begin{table}[h]
\centering
\caption{Architecture of the variational steering module.}
\label{tab:cvae_architecture}
\begin{tabular}{ll}
\toprule
Component & Configuration \\
\midrule
Encoder & MLP ($4096\rightarrow512\rightarrow512$) \\
Latent dimension & 256 \\
Latent heads & Linear ($512\rightarrow256$) for
$\boldsymbol{\mu}$ and $\log\boldsymbol{\sigma}^2$ \\
Property condition & 82-dimensional PLS basis vector \\
FiLM layers & Two Linear ($82\rightarrow256$) layers
for $G_\gamma$ and $G_\beta$ \\
Decoder & MLP ($256\rightarrow512\rightarrow512\rightarrow4096$) \\
\bottomrule
\end{tabular}
\end{table}

\paragraph{Training details.}
For each query, a new steering module is initialized
and adapted using the retrieved editing pairs.
The complete model configuration, optimization settings,
retrieval parameters, and generation settings are
summarized in Table~\ref{tab:implementation_details}.

\begin{table}[h]
\centering
\caption{Default model and experimental settings used in RASE.}
\label{tab:implementation_details}
\begin{tabular}{ll}
\toprule
Setting & Value \\
\midrule

\multicolumn{2}{l}{\textit{Backbone and steering module}}\\
Backbone model & MEGA-GRPO (Llama-3 8B) \\
Injection layer & 16 \\
Latent dimension & 256 \\
MLP hidden dimension & 512 \\

\midrule
\multicolumn{2}{l}{\textit{Query-specific adaptation}}\\
Optimizer & AdamW \\
Learning rate & $3\times10^{-4}$ \\
Weight decay & $10^{-2}$ \\
KL weight & 0.1 \\
KL warmup epochs & 5 \\
Gradient clipping norm & 1.0 \\
Adaptation epochs ($E$) & 15 \\

\midrule
\multicolumn{2}{l}{\textit{Retrieval}}\\
Retrieved pairs ($K$) & 10 \\
Prefilter size & 500 \\
Structure weight & 1.0 \\
Fingerprint radius & 2 \\
Fingerprint size & 2048 bits \\

\midrule
\multicolumn{2}{l}{\textit{Generation and candidate selection}}\\
Latent samples ($S$) & 5 \\
Maximum generation length & 64 tokens \\
Decoding strategy & Greedy decoding \\
Direction penalty & 1000 \\
Tanimoto threshold & 0.4 \\
Random seed & 42 \\

\bottomrule
\end{tabular}
\end{table}

\paragraph{Inference details.}
Each sampled latent representation produces a steering
vector used for candidate generation. Candidates are
generated using greedy decoding with a maximum generation
length of 64 tokens and ranked according to the
property-matching score described in
Appendix~\ref{app:scoring}.

On a single NVIDIA H100 GPU, the average end-to-end
inference time is approximately 36 seconds per query,
including retrieval ($\sim$0.1 s), query-specific
adaptation ($\sim$23 s), and candidate generation
($\sim$13 s).

\subsubsection{DrugAssist Baseline Setting}

Following the \emph{strict} setting of DrugAssist,
we convert each quantitative editing request into a
threshold-based instruction. For example, for a QED
increase task with $\Delta\mathrm{QED}=0.20$, the input
prompt is:

\begin{quote}
\small
How can we modify the molecule \texttt{[SMILES]} to
increase its QED value by at least 0.20 compared to
the pre-optimized value while keeping it similar to
the input molecule?
\end{quote}

The template is adapted to each task by replacing the
property name, editing direction, and target change.
We evaluate DrugAssist on four supported MEGA tasks:
QED ($\uparrow/\downarrow$), HBA ($\uparrow$), and
HBD ($\uparrow$). The generated molecules are evaluated
using the same property-specific success criteria as RASE.

\subsubsection{REINVENT4 Baseline Setting}

We use the released pretrained Mol2Mol prior and construct
one reward component for each target property, with target
values identical to those used by RASE. For multi-property
tasks, individual property rewards are aggregated using
the geometric mean.

We employ the Direct Augmented Posterior (DAP) learning
strategy with $\sigma=128$ and a learning rate of $10^{-4}$,
together with the \texttt{PenalizeSameSmiles} diversity
filter.

REINVENT4 generates up to 800 candidates per query
over 25 optimization steps with a batch size of 32.
At each step, all candidates generated so far form a
cumulative candidate pool. Invalid candidates are discarded,
and the final molecule is selected using the property-matching
criterion described in Appendix~\ref{app:scoring}.

\subsection{Detailed Single-Property Editing Results}
\label{app:single_property_results}

\subsubsection{Comparison with MEGA-GRPO}

Table~\ref{tab:single_property_full} reports the complete
evaluation results of MEGA-GRPO and RASE across the eight
single-property editing tasks, including molecular validity,
direction accuracy, property-change MAE, and editing success
rate.

\begin{table}[htbp]
\centering
\small
\setlength{\tabcolsep}{2pt}
\begin{tabular*}{\columnwidth}{
@{\extracolsep{\fill}}lcccccccc@{}
}
\toprule
\multirow{2}{*}{Task}
& \multicolumn{4}{c}{MEGA-GRPO}
& \multicolumn{4}{c}{\textbf{RASE (Ours)}} \\
\cmidrule(lr){2-5}
\cmidrule(lr){6-9}
& Valid.\,$\uparrow$ & Dir.\,$\uparrow$
& MAE\,$\downarrow$ & Succ.\,$\uparrow$
& Valid.\,$\uparrow$ & Dir.\,$\uparrow$
& MAE\,$\downarrow$ & Succ.\,$\uparrow$ \\
\midrule

101 LogP$\downarrow$
& 98.2 & \textbf{98.6} & 0.6279 & 58.0
& 98.2 & 97.4 & \textbf{0.2614} & \textbf{74.6} \\

102 LogP$\uparrow$
& \textbf{98.6} & \textbf{96.8} & 0.5725 & 58.0
& 97.2 & 95.5 & \textbf{0.2463} & \textbf{76.8} \\

103 QED$\uparrow$
& 98.8 & 88.7 & 0.0688 & 73.0
& \textbf{99.2} & \textbf{91.1} & \textbf{0.0598} & 73.0 \\

104 QED$\downarrow$
& 97.2 & \textbf{97.3} & 0.0874 & 66.0
& \textbf{98.0} & 96.7 & \textbf{0.0644} & \textbf{76.8} \\

105 TPSA$\downarrow$
& 98.4 & 94.7 & 5.812 & 77.2
& 98.4 & \textbf{95.1} & \textbf{3.345} & \textbf{78.4} \\

106 TPSA$\uparrow$
& 94.8 & \textbf{99.8} & 13.394 & 54.4
& \textbf{96.6} & 96.9 & \textbf{4.869} & \textbf{78.0} \\

107 HBA$\uparrow$
& \textbf{98.2} & \textbf{99.8} & 0.7434 & 77.6
& 95.0 & 97.7 & \textbf{0.4653} & \textbf{83.6} \\

108 HBD$\uparrow$
& 97.6 & 99.2 & 0.4980 & 89.8
& \textbf{99.0} & \textbf{99.8} & \textbf{0.1576} & \textbf{95.8} \\

\midrule
Average
& 97.7 & \textbf{96.8} & -- & 69.3
& 97.7 & 96.3 & -- & \textbf{79.6} \\

\bottomrule
\end{tabular*}
\caption{
Complete evaluation results of RASE and MEGA-GRPO
on eight single-property molecular editing tasks under
matched candidate budgets ($S=5$).
Validity, direction accuracy, and success rate are
reported as percentages.
Bold values indicate superior performance.
}
\label{tab:single_property_full}
\end{table}

\subsubsection{Per-Task REINVENT4 Optimization Curves}
\label{app:reinvent_task_curves}

To complement the average results reported in the main text,
we examine the per-task optimization trajectories of
REINVENT4 over 25 reinforcement-learning steps.
At each step, the final molecule is selected from the
cumulative candidate pool using the property-matching
criterion described in Appendix~A.4.
Property-change MAE is normalized by the corresponding
property-specific success tolerance to enable comparison
across molecular properties.

\begin{figure*}[htbp]
\centering
\includegraphics[width=0.8\textwidth]{
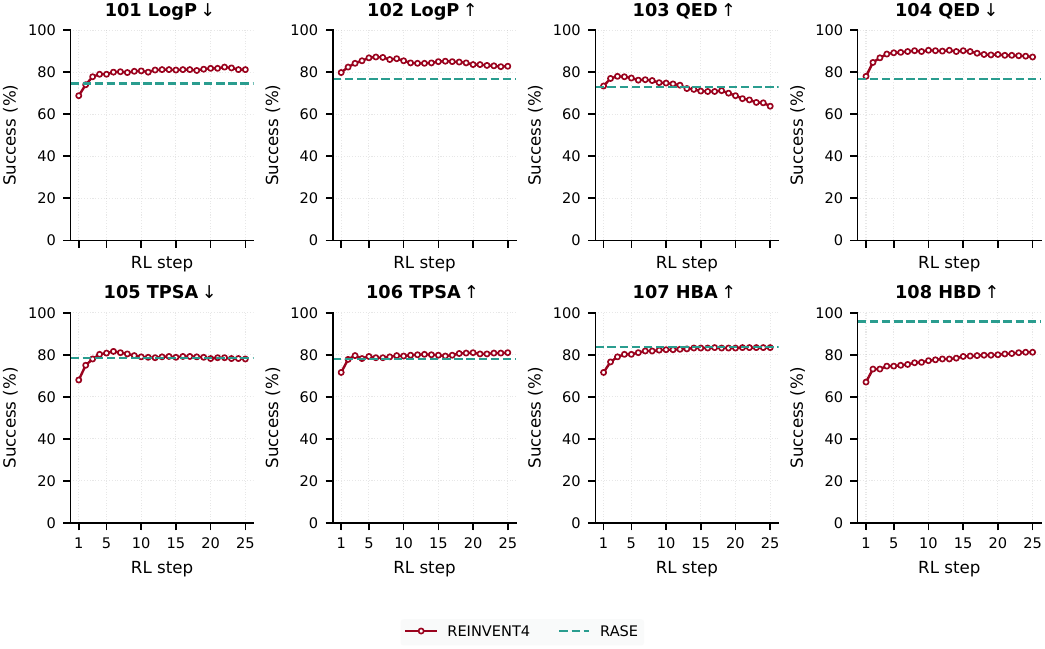}
\caption{
Per-task constrained success rate of REINVENT4 during
reinforcement learning optimization. Dashed lines indicate
the corresponding performance of RASE.
}
\label{fig:reinvent_task_success_curves}
\end{figure*}

\begin{figure*}[htbp]
\centering
\includegraphics[width=0.8\textwidth]{
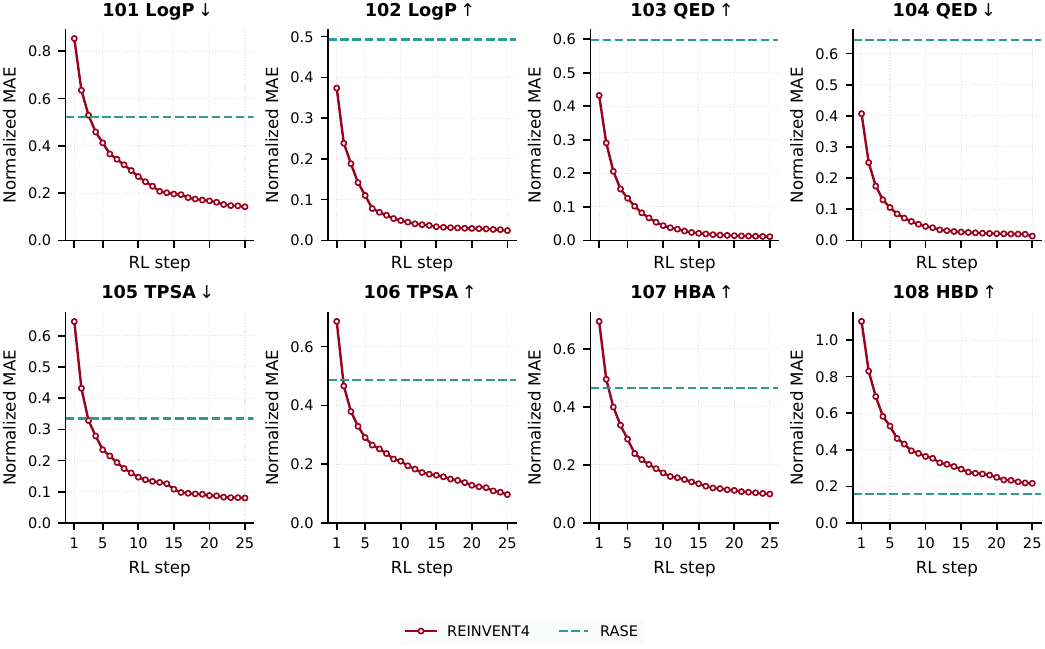}
\caption{
Per-task normalized property-change MAE of REINVENT4
during reinforcement learning optimization. Dashed lines
indicate the corresponding MAE achieved by RASE.
Lower values are better.
}
\label{fig:reinvent_task_mae_curves}
\end{figure*}

Figure~\ref{fig:reinvent_task_success_curves} shows that
the optimization trajectories vary across tasks.
After 25 optimization steps, REINVENT4 achieves higher
success rates than RASE on Tasks~101, 102, 104, and 106,
while obtaining comparable results on Tasks~105 and 107.
On Task~108, REINVENT4 improves progressively but remains
below RASE throughout the optimization process.
Task~103 exhibits an initial improvement followed by
a gradual decline in success rate. As shown in Figure~\ref{fig:reinvent_task_mae_curves},
normalized MAE decreases across all eight tasks as
the cumulative candidate pool expands.
After 25 optimization steps, REINVENT4 achieves
lower normalized MAE than RASE on seven of the eight
tasks, with Task~108 being the only exception. Overall, RASE achieves competitive constrained editing
performance with substantially fewer generated
candidates and without iterative policy updates.

\subsection{Qualitative Analysis}
\label{app:editing_cases}

\begin{figure*}[!t]
    \centering
    \includegraphics[width=\textwidth]{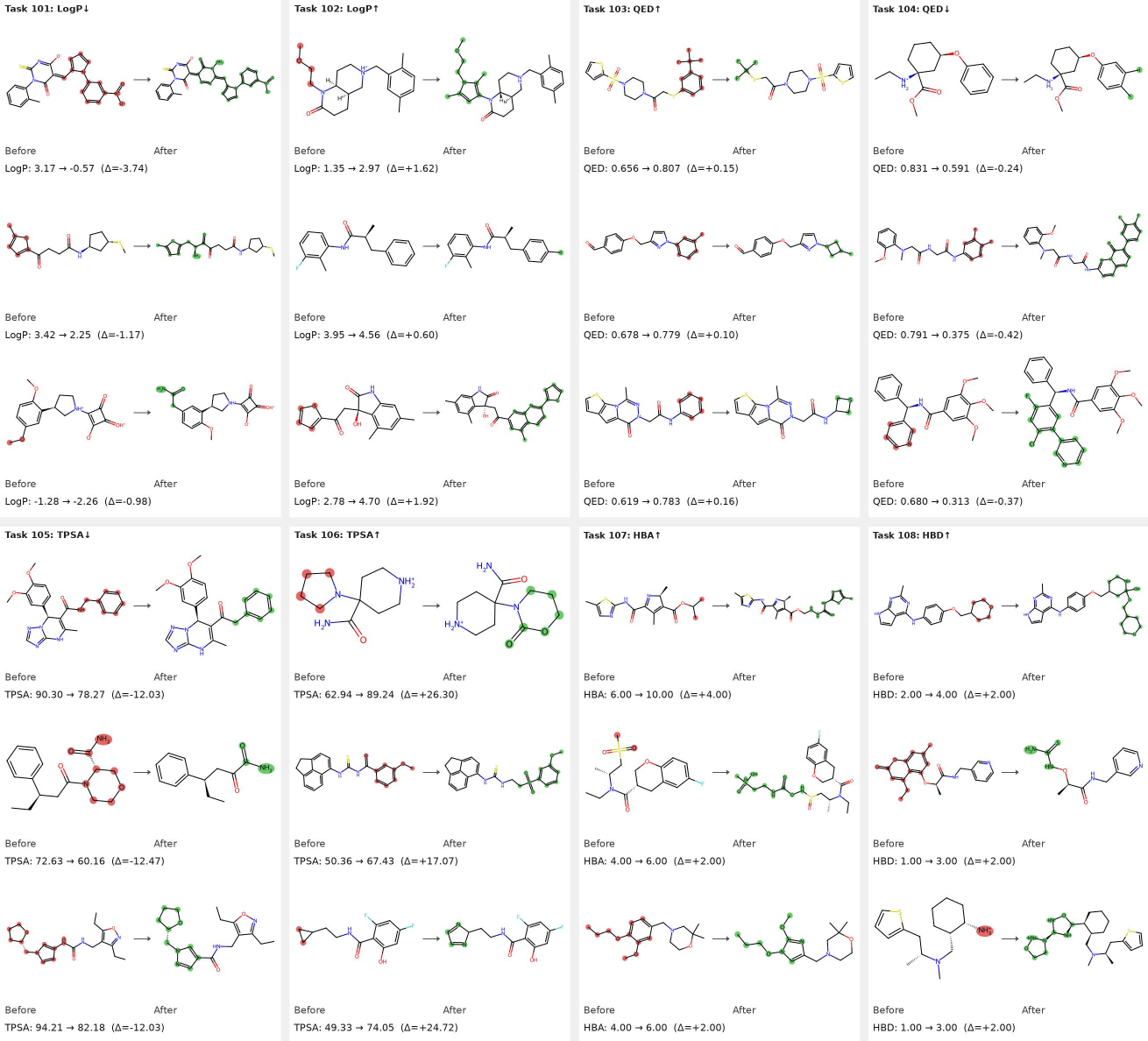}
    \caption{Representative molecular editing examples for the
eight single-property tasks in the MEGA benchmark.
For each task, the input molecule (Before) and the edited
molecule generated by RASE (After) are shown together with
the corresponding property values before and after editing.}
    \label{fig:qualitative_cases}
\end{figure*}

Figure~\ref{fig:qualitative_cases} presents representative editing
examples for all eight single-property tasks, illustrating
structural modifications consistent with the desired property
changes. For example, in Task~107 (HBA$\uparrow$), the generated
molecule increases the hydrogen-bond acceptor count from 6 to 10
by introducing an oxygen-rich polar fragment that contributes
multiple additional acceptor atoms. Likewise, in Task~106
(TPSA$\uparrow$), the generated molecule introduces additional
polar oxygen- and nitrogen-containing functional groups,
increasing the topological polar surface area from 62.94 to 89.24.
In both cases, the structural modifications directly affect
molecular motifs relevant to the target properties.
These examples illustrate the ability of retrieval-guided
adaptation to produce chemically meaningful, property-specific
structural modifications.

\subsection{Detailed Multi-Property Editing Results}
\label{app:multi_property_results}

\begin{table*}[htbp]
\centering
\small
\setlength{\tabcolsep}{4pt}
\begin{tabular*}{\textwidth}{
@{\extracolsep{\fill}}lcccccc@{}}
\toprule
& \multicolumn{3}{c}{Success Rate (\%) $\uparrow$}
& \multicolumn{3}{c}{All-Direction Acc.\ (\%) $\uparrow$} \\
\cmidrule(lr){2-4}
\cmidrule(lr){5-7}
Task & MEGA-GRPO & REINVENT4 & RASE
     & MEGA-GRPO & REINVENT4 & RASE \\
\midrule

201 LogP$\downarrow$+HBA$\uparrow$
& 41.0 & 73.0 & \textbf{81.0}$^{*}$
& 98.0 & \textbf{100.0} & 97.0 \\

202 LogP$\uparrow$+HBA$\uparrow$
& 50.0 & \textbf{86.0} & 61.0
& 93.8 & \textbf{100.0} & 93.8 \\

203 LogP$\downarrow$+HBD$\uparrow$
& 40.0 & 76.0 & \textbf{78.0}$^{*}$
& \textbf{100.0} & \textbf{100.0} & 99.0 \\

204 LogP$\uparrow$+HBD$\uparrow$
& \textbf{70.0} & 64.0 & 69.0
& \textbf{99.0} & 97.9 & 98.0 \\

205 LogP$\downarrow$+TPSA$\downarrow$
& 39.0 & 30.0 & \textbf{48.0}
& 88.9 & 89.5 & \textbf{97.0} \\

206 LogP$\downarrow$+TPSA$\uparrow$
& 26.0 & \textbf{64.0} & 62.0$^{*}$
& 99.0 & \textbf{100.0} & 98.0 \\

\midrule
Average
& 44.3 & 65.5 & \textbf{66.5}
& 96.5 & \textbf{97.9} & 97.1 \\
\bottomrule
\end{tabular*}
\caption{
Per-task results on the six dual-property editing tasks.
$^{*}$ denotes $p<0.05$ against MEGA-GRPO under a
paired exact McNemar test.
}
\label{tab:multi_property_success}
\end{table*}

Table~\ref{tab:multi_property_success} reports per-task
success rates and all-direction accuracy on the six
dual-property editing tasks.

\subsection{Additional Ablation and Analysis}
\label{app:additional_analysis}

\subsubsection{Effect of Steering Mechanisms}
\label{app:steering_mechanism}

To assess the contribution of variational activation steering,
we compare RASE with three alternative approaches under
matched candidate budgets and selection criteria.

\textbf{Retrieval-matched prompting.}
This approach incorporates the same retrieved editing pairs
as RASE into the input prompt as in-context examples,
without learning or injecting steering vectors.
On Task~106 (TPSA$\uparrow$), with 500 evaluation molecules
and $S=5$, retrieval-matched prompting achieves 47.6\%
success, compared with 54.4\% for MEGA-GRPO and 78.0\%
for RASE.

\textbf{Zero-learning local editing.}
This approach constructs a local molecular neighborhood
using predefined graph-editing rules, including atom
replacement, substituent addition, atom deletion, and
bond-order modification. After removing invalid molecules
and duplicates, candidates are randomly sampled and ranked
using the same selection criterion as RASE, without retrieval
or model adaptation.
On Task~102 (LogP$\uparrow$), with 500 evaluation molecules
and $S=5$, this approach achieves 65.0\% success, compared
with 58.0\% for MEGA-GRPO and 76.8\% for RASE.

\textbf{Deterministic MLP Steering.}
This approach replaces the variational encoder with
a deterministic MLP while retaining the FiLM-conditioned
decoder. The module is optimized using the generation
loss without KL regularization, under identical retrieval
and adaptation settings. At inference, candidate diversity
is obtained through token-level sampling with a fixed
query-specific steering vector.
On Task~102, deterministic steering achieves 70.0\%
success at $S=5$, compared with 76.8\% for RASE
(paired $p=0.002$). At $S=10$, it achieves 74.2\%,
compared with 61.8\% for MEGA-GRPO and 84.6\% for RASE.

These results support the contribution of variational
activation steering beyond retrieval-based prompting,
rule-based editing, and deterministic steering.

\paragraph{Structural Preservation and Novelty.}
Across the eight single-property tasks, RASE achieves
a mean molecular novelty of 84.4\% and a Bemis--Murcko
scaffold retention rate of 32.7\%, compared with
89.4\% and 62.2\% for MEGA-GRPO, respectively.
These results reveal a trade-off between quantitative
property control and strict structural preservation.
The lower novelty may reflect the influence of retrieved
transformations, although most generated molecules remain
novel. Additional scaffold-aware constraints may be
beneficial when preservation of the molecular core
is required.

\subsubsection{Hyperparameter Sensitivity}
\begin{table}[h]
\centering
\begin{minipage}[t]{0.48\textwidth}
\centering
\caption{Effect of $K$ on Task~107 (HBA$\uparrow$), $E=15$ fixed.}
\label{tab:sweep_topk}
\begin{tabular}{cccc}
\toprule
$K$ & DirAcc\,(\%) & MAE & Success\,(\%) \\
\midrule
5  & 96.8 & 0.579 & 81.0 \\
\rowcolor{defaultgray} 10 & 95.0 & 0.440 & 88.0 \\ 
20 & 99.0 & 0.204 & \textbf{92.0} \\
50 & 99.0 & \textbf{0.172} & 91.0 \\
\bottomrule
\end{tabular}
\end{minipage}%
\hfill
\begin{minipage}[t]{0.48\textwidth}
\centering
\caption{Effect of $E$ on Task~107 (HBA$\uparrow$), $K=10$ fixed.}
\label{tab:sweep_epochs}
\begin{tabular}{cccc}
\toprule
$E$ & DirAcc\,(\%) & MAE & Success\,(\%) \\
\midrule
5  & 98.9 & 0.634 & 78.0 \\
10 & 100.0 & 0.485 & 84.0 \\
\rowcolor{defaultgray} 15 & 96.8  & 0.355 & 83.0 \\ 
30 & 99.0  & \textbf{0.296} & \textbf{88.0} \\
\bottomrule
\end{tabular}
\end{minipage}
\end{table}
\paragraph{Number of retrieved pairs ($K$).}
Table~\ref{tab:sweep_topk} reports results for $K \in \{5, 10, 20, 50\}$ with $E=15$ fixed.
Performance improves consistently from $K=5$ to $K=20$, with success rate rising from 81\% to 92\% and MAE decreasing from 0.579 to 0.204. Gains diminish beyond $K=20$.
We adopt $K=10$ as the default to balance retrieval diversity against computational cost.

\paragraph{Number of adaptation epochs ($E$).}
Table~\ref{tab:sweep_epochs} reports results for $E \in \{5, 10, 15, 30\}$ with $K=10$ fixed.
MAE decreases monotonically with more epochs while success rate improves from 78\% at $E=5$ to 88\% at $E=30$.
We adopt $E=15$ as the default, which achieves a favorable trade-off between adaptation quality and wall-clock time.

\end{document}